# Topology Optimized Integrated Silicon Nitride Mode Converters in Visible Range

Q. Sheng,[1] and H. Caglayan,[1]

[1] Department of Electrical Engineering, Eindhoven University of Technology, Eindhoven, 5600MB, The Netherlands

***Abstract***

*We present two compact silicon nitride (SiN) mode converters designed by adjoint-based topology optimization for $TE_0$ to $TE_1$ and $TE_0$ to $TE_2$ conversion. Their design regions measure 10 × 4 and 10 × 5 $μm^2$ and simulated conversion efficiencies are above −0.85 dB and approximately −1.12 dB over 450–650 nm, respectively. Measured insertion losses at 450 and 633 nm are 0.935 and 1.14 dB for the $TE_0$ to $TE_1$ converter, and 0.91 and 1.23 dB for the $TE_0$ to $TE_2$ converter. Simulations also reveal sensitivity to lateral dimensional variations, particularly at the short-wavelength edge.*

## 1. INTRODUCTION

Visible-wavelength photonic integrated circuits (VIS-PICs) can provide large-scale control and processing of optical signals for applications including visible light communication, quantum photonics, and biological stimulation and imaging [1]-[4]. To increase the capacity for on-chip optical signal processing, multiplexing techniques based on wavelength, polarization, and spatial mode can be employed. In mode-division multiplexing (MDM), different spatial modes can carry parallel signals through the same multimode waveguide. Access to higher-order modes is also critical beyond communication. For example, a multimode photonic circuit has been proposed to control light delivery for trapped-ion addressing [5]. In bimodal biosensors, the fundamental and higher-order modes have different evanescent-field overlaps with the sensing surface. Biomolecular binding therefore changes their effective indices differently, producing a measurable relative phase shift [6]. These applications motivate the development of components, transforming fundamental mode into higher-order modes.

One directional coupler has been demonstrated at 473 nm, achieving a three higher-order modes conversion and theoretical bandwidth of 100 nm [7]. While it demonstrates the potential of visible-wavelength MDM, the wavelength dependency of modal profile at short wavelength in visible light makes challenging to make efficient mode conversion across a broad wavelength range. Inverse design provides an approach to addressing this problem. Compared to conventional forward design that typically optimizes a limited number of geometric parameters, inverse design provides a larger number of degrees of freedom (DoF) by allowing the material distribution within the design region to be freely tailored. By specifying the desired target-mode response in a broad wavelengths range, the algorithm searches for a geometry that supports efficient conversion across the design band. This flexibility enables the exploration of compact device geometries for broadband operation.

In this paper, we design two mode converters to transform fundamental $TE_0$ mode to $TE_1$ and $TE_2$ mode by adjoint based topology optimization. The devices are designed for 450–650 nm, with simulated conversion efficiencies exceeding −0.85 dB and −1.12 dB, respectively, and achieves a high compactness of 10×4 $μm^2$ and 10×5 $μm^2$. The converters are fabricated on a 200 nm Silicon Nitride (SiN) platform, and their insertion losses are characterized at 450 nm and 633 nm.

## 2. DEVICE DESIGN AND FABRICATION

Both converters were implemented in a 200 nm thick SiN layer on a 2.24 μm thick silicon dioxide ($SiO_2$) lower cladding. Each converter connected to a 300 nm wide single mode input waveguide to a multimode output waveguide through a rectangular design region. The design regions are 10 × 4 $μm^2$ for the $TE_0$ to $TE_1$ converter and 10 × 5 $μm^2$ for the $TE_0$ to $TE_2$ converter, with respective output waveguide widths were 700 nm and 1 μm.

The converters are designed using Lumopt, a Python-based wrapper for density-based topology optimization. The topology optimization starts by dividing the design region into 20 nm×20 nm pixels and uniformly initialized with the average refractive index of SiN core and $SiO_2$ cladding. Topology optimization allows pixel indices to vary continuously between SiN core and $SiO_2$ cladding to enable high conversion efficiency. The pixel indices are updated iteratively by the adjoint method. In adjoint method, gradient of indices change can be derived from two 3D finite-difference time-domain (FDTD) by Ansys Lumerical, while forward simulation excites fundamental $TE_0$ mode and evaluate the overlap of the output field with the target mode, and adjoint simulation launched the target mode from the output port and propagate backwards. Using these fields, the gradient with respect to the refractive index distribution is calculated and passed to a line-search optimizer from SciPy to update the pixel indices. To improve fabrication feasibility, a projection function is applied to drive the pixel indices towards the discrete values of SiN and $SiO_2$, while a circular top-hat convolution filter with a radius of 100 nm is used to smooth the material distribution and suppress small features and sharp corners. Figure 1 (a) and (b) show the optimized geometries and simulated electric-field distributions.

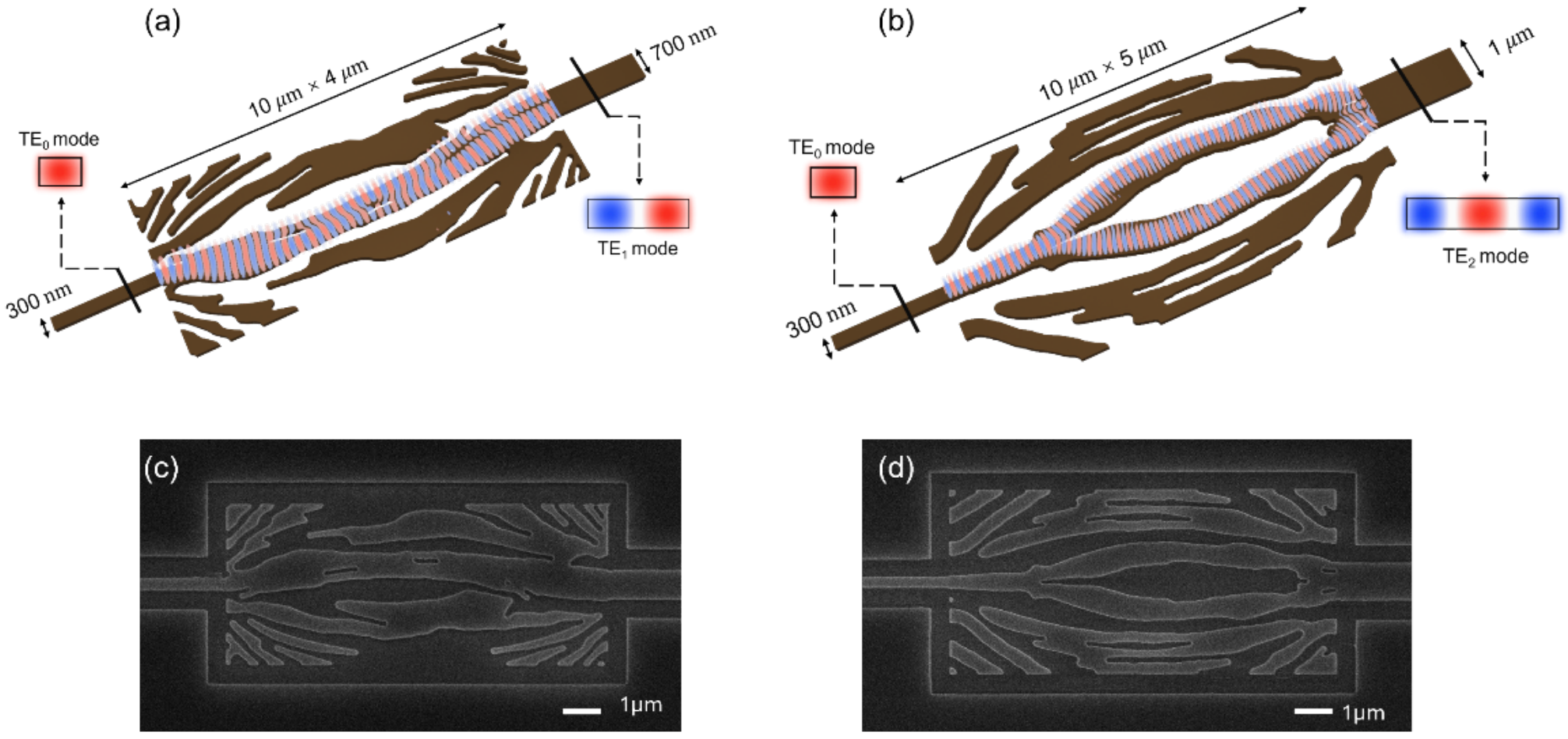

*Figure 1 Inverse designed mode converters. (a) Device geometries and $E_y$ fields of $TE_{00}$ to $TE_{01}$ and, (b) $TE_{00}$ to $TE_{02}$ mode converter. SEM picture of (c) TE0to1 mode converter, (d) TE0 to TE2 mode converter.*

The devices were fabricated in the SiN layer deposited by low-pressure chemical vapor deposition (LPCVD). The layouts were patterned using electron-beam lithography (EBL) and transferred into the SiN layer by dry plasma etching. A 1 μm thick $SiO_2$ upper cladding was subsequently deposited using plasma-enhanced chemical vapor deposition (PECVD) as top cladding. SEM images of the fabricated converters are shown in Figure 1 (c) and (d).

## 3. RESULT AND DISCUSSION

The simulated target-mode conversion efficiencies of two converters are shown in Figure 2 (a) and (b). For the $TE_0$ to $TE_1$ converter, the conversion efficiency remains above −0.85 dB over the 450–650 nm design band, with an average of −0.59 dB and a peak of approximately −0.51 dB at 464 nm. The 1-dB bandwidth, defined as the wavelength range over which the efficiency remains within 1 dB of its peak value, is 308 nm. The $TE_0$ to $TE_2$ converter maintains an efficiency above −1.12 dB over the same design band, with an average of −0.66 dB and a peak of approximately −0.49 dB at 496 nm. Its 1-dB bandwidth is 294 nm. Compared to adiabatic directional couplers [7], the design regions of our mode converters are nearly two orders of magnitude shorter, while maintaining simulated broadband conversion for almost 300 nm.

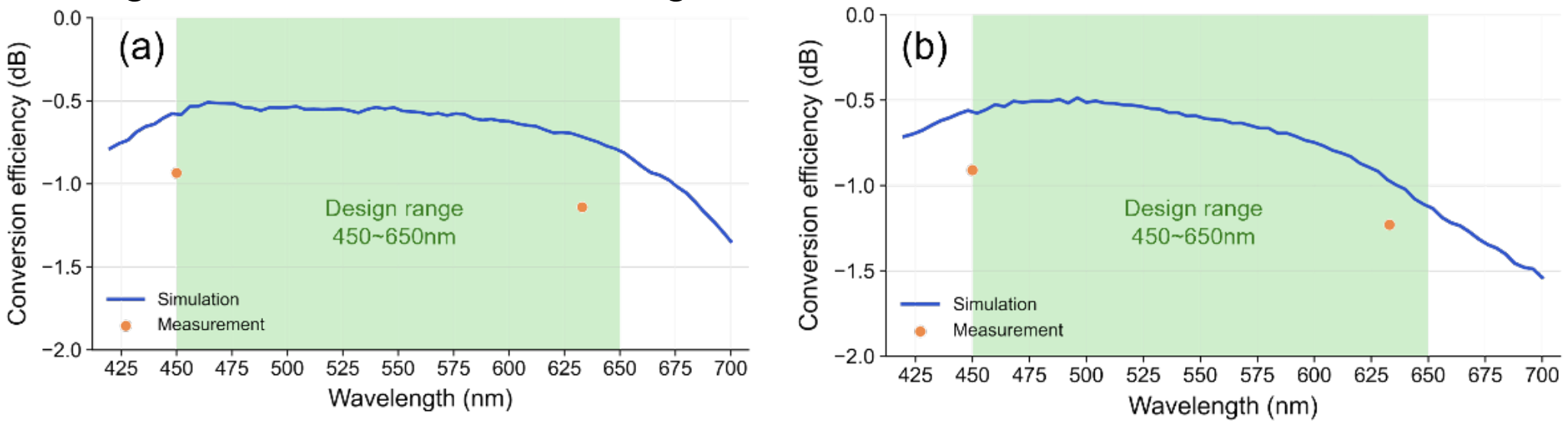

*Figure 2 Simulated target mode conversion efficiency of (a) $TE_0$ to $TE_1$ converter and (b) $TE_0$ to $TE_2$ converter, and measured result*

The fabricated mode converters were characterized at 450 nm and 633 nm using an edge-coupling setup. Test structures containing different numbers of cascaded converters were measured. The measured transmission in dB was linearly fitted as a function of the number of converters, and the per-device insertion loss was obtained from the slope of the fit. For the $TE_0$ to $TE_1$ converter, the extracted insertion loss was 0.935 dB at 450 nm and 1.14 dB at 633 nm. The corresponding values for the $TE_0$ to $TE_2$ converter were 0.91 dB and 1.23 dB, respectively. Measurements at additional wavelengths are needed to determine the experimental spectral response and bandwidth.

Difference between simulation and measurement can arise from fabrication-induced deviations in the device geometries. EBL and dry etching can alter narrow features and round sharp corners, causing the fabricated structures to differ from the optimized layouts [8],[9]. Such variations will affect the conversion response, especially inverse designed structures as they involve small features. To analyze the sensitivity of such lateral dimensional variations, we simulated the undersized and oversized geometries in Table 1.

*Table 1 Average and minimum target-mode conversion efficiencies over the 450–650 nm design band for the nominal designs and under lateral undersizing and oversizing variations of 10 and 20 nm.*

| | | Lateral oversizing | | nominal | Lateral undersizing | |
|---|---|---|---|---|---|---|
| | | 20 nm | 10 nm | | 10 nm | 20 nm |
| $TE_0$ to $TE_1$ converter | minimum conversion efficiency (dB) | -2.30 | -1.56 | -0.85 | -1.09 | -1.82 |
| | average conversion efficiency (dB) | -1.62 | -1.05 | -0.59 | -0.88 | -1.49 |
| $TE_0$ to $TE_2$ converter | minimum conversion efficiency (dB) | -2.36 | -1.23 | -1.12 | -1.20 | -1.44 |
| | average conversion efficiency (dB) | -1.19 | -0.80 | -0.66 | -0.83 | -1.20 |

Both converters exhibit lower averaged and minimum conversion efficiencies under the investigated lateral dimensional variations. For the $TE_0$ to $TE_1$ converter, the minimum efficiency is 0.71 and 0.24 dB lower than the nominal design under 10 nm variations, respectively. The corresponding reductions are 1.45 and 0.97 dB under 20 nm variations. For the $TE_0$ to $TE_2$ converter, the corresponding reductions are 0.11 and 0.08 dB under 10 nm oversizing and undersizing, and 1.24 and 0.32 dB under 20 nm variations, respectively. Consider a maximum reduction of 1 dB relative to the nominal response, both converters can accept more than 10 nm variations during fabrication. It is also worth noting that, for the investigated variations, both converters exhibit smaller maximum efficiency reduction under lateral undersizing than under oversizing. This difference may be related to the narrowing of holes and gaps caused by oversizing, which can alter the mode-conversion response.

## 4. CONCLUSION

We designed two broadband and ultra-compact SiN mode converters for $TE_0$ to $TE_1$ and $TE_2$ conversion using inverse design. The devices achieve high simulated conversion efficiencies of −0.85 dB and −1.12 dB, respectively, across the 450–650 nm design band, with 1-dB bandwidths of 308 nm and 294 nm. The fabricated devices exhibit insertion losses of 0.91–1.23 dB at 450 and 633 nm. Simulated lateral dimensional variations show that the reduction in minimum conversion efficiency remains below 1 dB for ±10 nm variations. These converters provide compact building blocks for mode-division multiplexing in visible-wavelength photonic integrated circuits. It also highlights the potential of inverse design for developing compact broadband building blocks for visible photonic circuits.